%% file: ctxd.tex
\documentclass[10pt, conference]{IEEEtran}

\usepackage{cite}

\ifCLASSINFOpdf
 \usepackage{graphicx}
\else
 \usepackage{graphicx}
\fi

\usepackage[hyphens]{url}

\usepackage{booktabs}
\usepackage{tablefootnote}
\usepackage{tabularx} 
\usepackage[printonlyused]{acronym}
\usepackage{subfigure}

\newcommand{\swproject}[1]{#1}
\newcommand{\oclib}{\swproject{openc2lib}}

\newcommand{\code}[1]{{\tt #1}}

\input{acronyms.tex}

\IEEEoverridecommandlockouts

\begin{document}

\title{Context Discovery for Digital Service Chain with OpenC2}

\author{%
\IEEEauthorblockN{Silvio Tanzarella}
\IEEEauthorblockA{DAUIN, Politecnico di Torino\\
Turin, Italy\\
silviotanzarella@gmail.com}
\and
\IEEEauthorblockN{Matteo Repetto}
\IEEEauthorblockA{IMATI, CNR\\
Genoa, Italy\\
matteo.repetto@cnr.it}
\thanks{This is the accepted version of the paper: S.~Tanzarella and M.~Repetto, ``Context Discovery for Digital Service Chain with OpenC2,'' in \emph{2025 IEEE 11th International Conference on Network Softwarization (NetSoft)}, 2025. The final published version is available at IEEE Xplore: https://doi.org/10.1109/NetSoft64993.2025.11080629.

\copyright~2025 IEEE. Personal use of this material is permitted. Permission from IEEE must be obtained for all other uses, in any current or future media, including reprinting/republishing this material for advertising or promotional purposes, creating new collective works, for resale or redistribution to servers or lists, or reuse of any copyrighted component of this work in other works.}
}

\maketitle

\begin{abstract}
Recent management paradigms for software-defined infrastructures bring more agility in the creation and operation of digital services, but also introduce new cyber-security issues due to fast-changing environments and dynamic topologies. 
Rigid and statically-configured architectures are no more suitable for managing cyber-security functions in mixed cloud/6G/\acs{IoT} environments, since the number, capabilities, and providers of such functions are expected to change at run-time. 

In this paper, we propose a context discovery protocol based on the \acs{OpenC2} language. It  recursively queries Context Providers that describe services, relationships, and cyber-security functions, in order to build the whole service context graph, also encompassing multiple networks and domains.  We provide a working implementation that covers OpenStack and Kubernetes environments, and we validate it in a software-defined 5G testbed. Our approach provides a more general context and uniform interface than existing service discovery protocols; furthermore,  the domain-specific language enables seamless integration in cyber-security frameworks.

\end{abstract}


%
\IEEEpeerreviewmaketitle

\section{Introduction}

Today, digital services are composed by chaining resources and functions from heterogeneous domains: \ac{NFV}, cloud/edge/fog applications, \ac{IoT}, and data \cite{matteo:21:02, cui:20}. These services evolve at runtime, driven by human or Artificial Intelligence (AI)-based orchestration, creating complex and constantly shifting security dependencies. As a result, traditional security perimeters become ineffective. \cite{matteo:18:08}.

Effective protection of such systems against cyber-threats becomes more challenging than ever, pushing the transition from manual and static configuration of isolated appliances  towards  adaptive and agile cyber-defense architectures \cite{matteo:24:05}. However, this requires continuous, fine-grained, timely, and accurate knowledge of the evolving context in which digital resources operate.


In this paper, we propose a Context Discovery mechanism that automatically creates and updates \acp{SCG} for digital services. Our work leverages the \ac{OpenC2} language, which provides a common and uniform interface to security functions \cite{openc2:19}. We propose a new Profile that describes the characteristics of digital resources and their topology, also including the position and capabilities of security functions. We implemented concrete Actuators for OpenStack and Kubernetes, and validated the whole framework in a mixed cloud environment, including \acsp{VM} and containers. 

The main novelty of our approach consists in the extension of a domain-specific language to provide fine-grained context to cyber-security appliances, which is needed to improve typical operations as i) identification of vulnerable components/configurations, ii) correlation of logs and alerts from interconnected components, iii) derivation of context-full \acp{IoC} and playbooks.

The rest of the paper is organized as follows. First, we give a brief overview of related work and technologies in Sec. \ref{sec:soa}, and describe the motivation and approach behind our work in Sec. \ref{sec:problem}. We give a brief primer of the \ac{OpenC2} architecture and language specification in Sec. \ref{sec:language}, before diving into the description of the Context Discovery profile in Sec. \ref{sec:ctxd}. We then describe the current implementation and its validation in Sec. \ref{sec:validation}. Finally, we give our conclusion in Sec. \ref{sec:conclusion}.

\section{Related work}
\label{sec:soa}

Automatic discovery of devices and services has been a recurring issue in computer networks, often encompassing remote control as well. Early protocols date back to the early 2000's, and include both proprietary solutions (Apple Bonjour and NetBIOS Service Discovery) and open standards (\ac{SSDP}  in \ac{UPnP} \cite{upnp:20}, \ac{DLNA} \cite{dlna:16}, \ac{WS-DD} \cite{ws-discovery:09}, \ac{SLP} \cite{slp:99}). They leverage multicast communication, hence they only work in local networks. More recently, software-defined technologies like the cloud and \ac{NFV} label and keep track of provisioned resources, hence intrinsically providing discovery capabilities.

With the raise of  security concerns, domain-specific discovery protocols for cyber-security have been proposed.  The \ac{MUD} \cite{lear:19} provides a mechanism to retrieve information about expected network requirements and usage from the vendor of \ac{IoT} devices, which are used to derive and enforce network policies. It can also be used to  build a network communication graph for identifying and block risky exposure of vulnerabilities \cite{morais:21}. However, the scope does not include the discovery and control of additional security functions.

The  \acs{GUARD} framework \cite{matteo:22:04}  introduced  a \ac{SDM} to discover the location of security functions, to describe their capabilities, and to configure them. Such \acp{SDM} were not originally intended for cybersecurity and lack alignment with its needs.

Both \ac{OpenC2} \cite{mavroeidis:20} and \ac{I2NSF}  \cite{lopez:18} provide abstract models of security capabilities and a common communication protocol to security functions. Such protocol is used to query their capabilities at run-time, as well as to control them. Only the  \ac{I2NSF} framework includes function-initiated registration of security capabilities \cite{hyun:23}, which could be used as discovery mechanism. However, they both lack implementations that cover a meaningful set of use cases \cite{matteo:23:12}.

Pushed by the growing complexity and vulnerabilities of software supply chains, the concept of \ac{SBoM} has recently gained interest to provide inventories of software components, dependencies, and relationships. However, the scope only includes data exchange formats (Cyclone DX \cite{cyclonedx:24}, \acs{SPDX} \cite{spdx:21}), and does not cover discovery capabilities. 

\section{Problem Statement and Approach}
\label{sec:problem}

Today, security teams often lack effective mechanisms to get homogeneous visibility over networks, applications, and endpoints, which is necessary to understand security risks and to apply effective enforcement actions \cite{forrester:20}. Commercial tools as \ac{CASB} must implement a large number of heterogeneous interfaces towards all different services, devices, and infrastructures, yielding to incomplete data, high complexity, low portability, and poor scalability. Moreover, this often results in siloed views, which miss the necessary dependencies and relationships between the different environments.


We define the ``context'' as any meaningful information about infrastructures, services, devices, applications and the relationships between them \cite{matteo:24:05}. This includes identity and ownership of digital services, their execution environment (namely software version, vendor, configurations, hardware), operational relationships (e.g., virtual machines hosted in cloud infrastructures) and communication patterns. Additionally, the placement and capabilities of security functions are important as well, in order to correlate alerts to their source context, and to promptly elaborate effective mitigation and reaction strategies tailored to the specific environment.

Currently, there is no standardized protocol or language to automatically discover and describe the environment of security functions. Multicast-based protocols for service discovery are not suitable for this purpose, because modern services are often deployed across networks and administrative boundaries. The \ac{MUD} also works in local networks (it only sends \acs{LLDP}, \acs{DHCP}, or 802.1X notifications to local network agents) and, further, it is strongly \ac{IoT}-tailored. \ac{CMS} indeed implements the expected capabilities, but with heterogeneous interfaces and data models, which motivated the creation of \acp{CASB}.

\begin{figure}[t]
\centering
\includegraphics[width=0.4\textwidth]{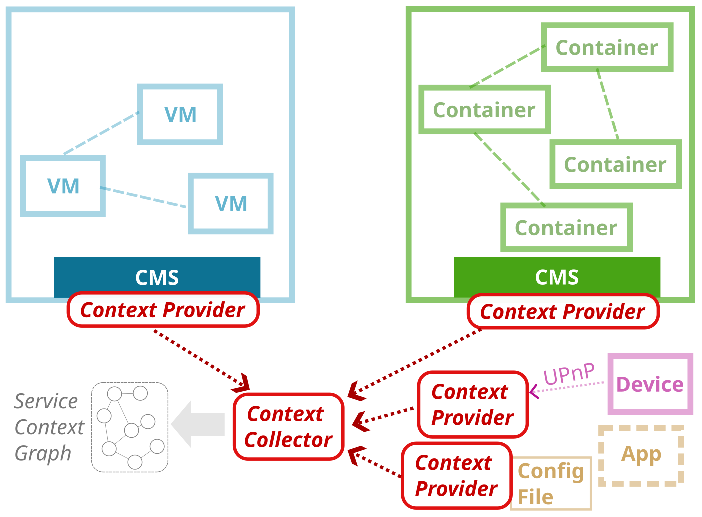}
\caption{Context Discovery architecture.}
\label{fig:context-architecture}
\end{figure}

We advocate the definition of a common, uniform, flexible, and portable interface that can be used between one or more \acp{CP}  (which expose the context of each environment) and a \ac{CC} (which gathers and merges the context into a service graph \cite{matteo:24:05}), as depicted in Fig. \ref{fig:context-architecture}. \acp{CP} should be natively embedded into digital resources (as in \ac{CMS}, \ac{IoT} devices), but there may also be proxies (e.g., for \ac{MUD}/\ac{UPnP}), and sidecars in case of environments that do not implement any management interface.  By recursively querying \acp{CP}, the \ac{CC} retrieves their current environment, and incrementally discovers additional interconnected \acp{CP}.\footnote{Our work assumes \acp{CP} have a mean to detect the mutual relationships between the exposed services. This is quite straightforward for \ac{CMS} (as validation in Sec. \ref{sec:validation} shows), and also feasible in many other cases, by parsing configuration files or monitoring network traffic patterns.}


Domain-specific languages as \ac{OpenC2} and \ac{I2NSF} look suitable for this purpose. Indeed, the registration feature of \ac{I2NSF} already provides a way to track security functions in the system; however, it must be initiated by security functions, and this makes it  cumbersome the re-configuration of hundreds of security functions in case the registration point changes. 
In our opinion, \ac{OpenC2} is the best option, because of its broader scope and native extension mechanisms \cite{matteo:23:12}, which can be used to model and control other security-related functions beyond pure monitoring and enforcement tasks.\footnote{As a matter of fact, an \ac{OpenC2} specification for \ac{SBoM} has been drafted: \url{https://github.com/oasis-tcs/openc2-ap-sbom/blob/working/ap-sbom-v1.0.md}.}

\section{\acl{OpenC2} overview}
\label{sec:language}

\ac{OpenC2} defines a communication protocol for the control of cyber-security functions and a language that abstracts their capabilities, while leaving sensing, analytics, and decision-making out of scope.

\subsection{Communication protocol}

\ac{OpenC2} uses  a client/server model, where  a \textit{Producer}  sends \textit{Commands} to a \textit{Consumer}, which executes them; the same entity can play both roles \cite{openc2-arch:22}. In response to commands, Consumers may generate a \textit{Response}, which carries the result of executing the command.

An \ac{OpenC2} Consumer can implement one or more security functions, and may also serve as a proxy to handle protocol conversions (e.g., to add an \ac{OpenC2} interface without changing the original code or software image).

\begin{figure}[t]
\centering
\includegraphics[width=0.45\textwidth]{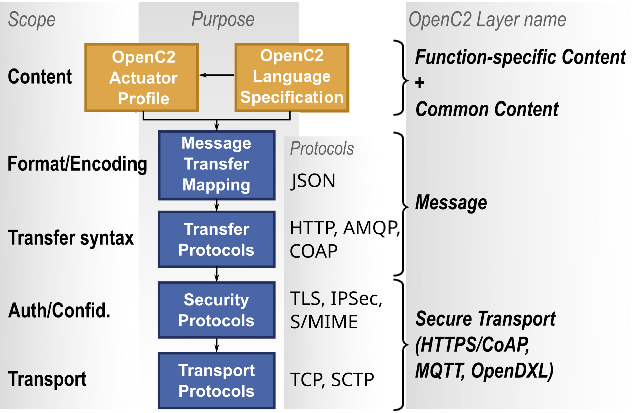}
\caption{\ac{OpenC2} layering model. Orange boxes falls under the scope of OpenC2, blue boxes are existing protocols.}
\label{fig:openc2}
\end{figure}

The whole protocol stack is shown in Fig. \ref{fig:openc2} \cite{openc2-arch:22}.
 At the top of the stack, the Content layer includes the abstraction and syntax of \ac{OpenC2} messages, including both common  and function-specific language elements, as defined by the \textit{Language Specification}  \cite{openc2:19}  and its extensions in \textit{Actuator Profiles} (e.g., \ac{SLPF} \cite{openc2-slpf:19}), respectively. 
While there are no strict implementation constraints on the abstraction model, the Message layer dictates how such content is encoded in a common format (a process known as \textit{serialization}) and transferred over the network. The  \textit{Transfer Specifications} map \ac{OpenC2}  metadata and serialized elements into specific protocol elements, e.g., \acs{HTTP} header and body, respectively. Currently, only  \acs{JSON}\footnote{\ac{JSON} is a human- and machine readable text format for storing and transporting data.} serialization is permitted, whereas both \acs{HTTPS} and \acs{MQTT} can be used as transfer  protocols.
Finally, Secure Transport conveys data in a secure way (e.g., TLS/TCP).

%

\subsection{Language and abstraction}

The Language Specification \cite{openc2:19} defines the common syntax for  \ac{OpenC2} Commands and Responses in a transfer-agnostic way. 

A Command follows typical language patterns, with a subject (Actuator), a verb (Action), an object (Target), and complements (Arguments). It contains:
\begin{itemize}
\item \textbf{Action}: the instruction, task or activity to be performed (e.g., start, stop, locate, set, update, create).
\item \textbf{Target}: the object  affected by the execution of the instruction (e.g., a file, an email, a network connection, a device).
\item \textbf{Arguments}: additional information on how the command is performed (e.g., time interval, duration, periodicity).
\item \textbf{Actuator}: the entity that executes the action (e.g., firewall, \acl{IDS}).
\end{itemize}
Both Targets and Actuators can be specified with different levels of granularity, namely they may identify either a specific object, or a list  or a  group of objects.

The  Language Specification defines a \textit{standard} set of actions and a \textit{baseline} collection of targets.  This means that the set of actions must be the same for every implementation and no additions are allowed. Instead, new targets can be defined for specific cybersecurity functions, to better account for their specific purpose.  This approach balances the need for commonality and interoperability, while recognizing  the diversity of implementations.

Each element in \acs{OpenC2} Commands and Responses is defined in terms of primitive types (e.g., binary, integer, string) and derived structures (e.g., array, map, enumerated). Structures are recursively used and coupled with semantic constraints to derive typical data objects, as IP/MAC addresses, emails, domain names, dates and times, digests, etc.

A Response contains the following elements:
\begin{itemize}
\item \textbf{Status}: An integer that represents the exit status of the command execution.
\item \textbf{Status text}: A human-readable description of the status.
\item \textbf{Result}: a list of key/value pairs produced by the execution of the command.
\end{itemize}


\subsection{Actuator profiles}

The Language Specification provides a broad set of Actions to cover almost any possible discovery, control, and manipulation operation. However, the whole set of Actions is unlikely meaningful for every security function. Moreover, beyond the common syntax, interoperability needs a common semantics that ensures Actions, Targets, and Arguments are used consistently for the same kind of function.

Actuator Profiles define  semantic  constraints and language extensions for  specific cyber-defense functions.
An Actuator Profile defines the possible combinations of Actions and Targets, including the corresponding Arguments,
 in the form of a \textit{command matrix}. 
 
A Profile may also include extensions to the base language. For instance, a typical firewall uses rule numbers, dropping strategies (drop/reject), and packet direction (in/out) in the definition of filtering rules, which can be defined as additional language Targets and Arguments.

Currently, there are several working documents for different appliances, but only the profile for stateless packet filtering has been formally published  \cite{openc2-slpf:19}.

\section{Context Discovery Profile}
\label{sec:ctxd}

The Context Discovery Profile defines the abstraction for \ac{CP} functions, according to the discussion in Sec. \ref{sec:problem}. This Profile is made of: 
\begin{itemize}
\item the set of allowed actions, taken from the Language Specification \cite{openc2:19};
\item  Targets and Arguments extensions that represent  context data and discovery options;
\item additional data types to describe the context;
\item semantic constraints that dictate the meaningful composition of Actions-Targets-Arguments, as well as the expected Response content.
\end{itemize} 

We define the namespace of our Context Discovery Profile as ``ctxd''.\footnote{Since the proposed function has very general applicability, we did not use a private namespace (namely, prefixed by ``x-''). However, this can be easily changed in the profile declaration code.}

\subsection{Data Model}

The data model is the concrete abstraction of the context. It is based on the following main objects:
\begin{itemize}
\item A \textit{Service} identifies a virtual or physical digital resource; it describes its version, release, origin, vendor, location, owner. In case of complex systems (e.g., \ac{NFV} network service), it may contain pointers to external sub-service definitions, so to provide a hierarchical description. A Service also includes the list of security functions that protect it. Finally, the Service  contains the reference to the \ac{CP} that maintains its data, represented by a \textit{Consumer} data type.
\item A \textit{Service-Type} provides a rough classification of Services into a few set of common resource types: \ac{VM}, Container, Cloud, etc.
\item A \textit{Link} describes the relationship between Services. It gives information about its instance, location,  configuration, and type. The latter  indicates the type of relationship (e.g., network link, \ac{API}, hosting) by the  \textit{Link-Type}.  Links can be protected by security functions too (e.g., \ac{WAF} in between web services).  Each Link can have one or more Services connected, which are denoted as Peers.
\item A \textit{Peer} associates a Service with its \ac{CP}. This relationship is used by a \ac{CC} to iteratively discover and crawl the whole service graph.
\item A \textit{Consumer} contains the network address and communication stack (i.e., serialization format and transfer protocol) of an \ac{OpenC2} Consumer instance.
\item A \textit{SecurityFunction} links a security function (identified by its actuator specifiers) to the \ac{OpenC2} Consumer that hosts it. 
\end{itemize}

\begin{figure*}[t]
\centering
\includegraphics[width=\textwidth]{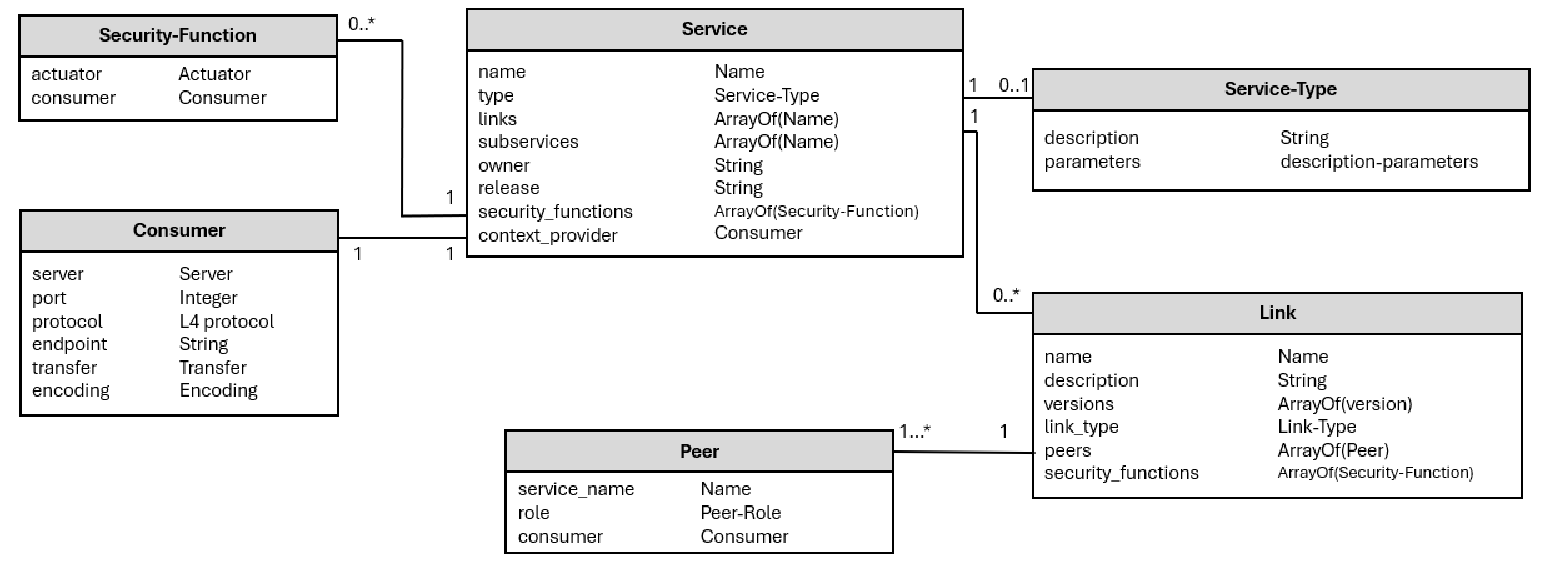}
\caption{Data model of the Context Discovery abstraction.}
\label{fig:datamodel}
\end{figure*}

Fig. \ref{fig:datamodel} shows the data model diagram.

\subsection{Actions, Targets, Arguments, and Actuator Specifiers}

The Language Specification provides a \code{query} action to request information. It is mostly conceived to be used with the \code{features} target to retrieve the capabilities of an Actuator. We further extend the semantic of the \code{query} action with an additional \code{context} target, which can be used to collect context description from a \ac{CP}.

The \code{context} target may contain a list of requested Services and Links. In this case, the Actuator only describes such resources, otherwise it returns all resources it manages. Since the description includes many fields (especially for large environments, as the cloud), we also provide a \code{name\_only} boolean argument that can be set to only retrieve the name of services/links.\footnote{The \code{name\_only} argument is expected to be used with an empty \code{context} target. The Producer may retrieve full information of selected resources with a following query.}

Finally, we include both \code{domain} and \code{asset\_id} fields as Actuator specifiers, namely the identifiers of the Actuator within a Consumer. The first one could be used to associate the \ac{CP} to a given domain name, for facilitating its identification.

\subsection{Response Results}

The Response from a Context Discovery Actuator includes the list of Services and Links (or, alternatively, their names in case the \code{name\_only} option was used) in the Results field. The concrete definition of Services and Links data types follows the general model in Fig. \ref{fig:datamodel}. This includes the most common digital resources (i.e., cloud, application, \ac{IoT}, container, \ac{VM}) and relationship types (i.e., network flow, hosting, control, protect). Full detail of the data model are included in the online documentation.\footnote{Context Discovery Actuator Profile: \url{https://github.com/mattereppe/openc2lib/blob/main/docs/CTXD\%20documentation.md}.}

\section{Implementation and Validation}
\label{sec:validation}

We implemented and validated the Context Discovery function in a mixed cloud environment. Validation entailed the correct reporting of service and topology information, as well as verification of the  \ac{OpenC2} syntax correctness. The implementation is freely available, also including the whole test suite.\footnote{openc2lib GitHub repository: \url{https://github.com/mattereppe/openc2lib}.}

\subsection{Implementation}
\label{sec:validation:implementation}

The implementation of Context Discovery leveraged our Python \oclib\ library, which provides a flexible and extensible way to develop \ac{OpenC2} entities. The library allowed us to easily define a new  \code{ctxd} Profile (name, data types, syntax constraints), and to implement concrete actuators that interface to different \ac{CMS}. 
Technically speaking, we implemented Actuator Managers, according to the nomenclature of the \ac{OpenC2} architecture \cite{openc2-arch:22}.\footnote{An Actuator Manager is an Actuator that translates \ac{OpenC2} messages into the native \ac{API} of the security function. A true Actuator would embed the \ac{OpenC2} interface into the native security function code.}

We created both a Consumer and a Producer. The former is a fully-functional Context Discovery function that listens for and answers to  \ac{OpenC2} Commands. The latter is mostly conceived for demonstration and validation, since in real use cases it will be integrated in cyber-security tools. We implemented a  base Python class for the Context Discovery Actuator  that provides all common functions (i.e., the business logic to manage the requests), and two derived classes to collect information from OpenStack and Kubernetes. Full implementation details are given in \cite{tanzarella:24} and in the online documentation.

\subsection{Demonstration Environment}
\label{sec:validation:environment}

\begin{figure}[t!]
\centering
\includegraphics[width=0.5\textwidth]{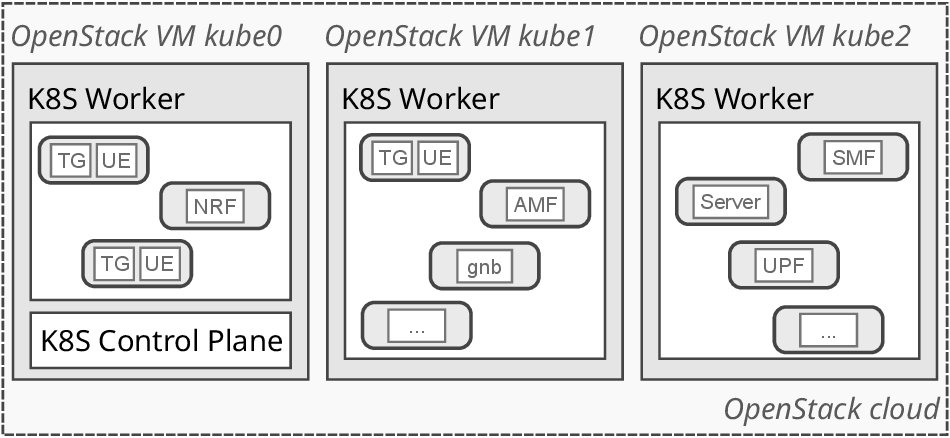}
\caption{Experimental infrastructure and Kubernetes services (placement of containers is purely illustrative).}
\label{fig:usecase}
\end{figure}

We used a Kubernetes cluster running in an OpenStack installation as validation infrastructure. Additionally, we ran a 5G core, emulated 5G Access Network and users, and web server in the Kubernetes ``my5gtestbed'' namespace \cite{matteo:23:06}, which is also freely available.\footnote{\url{https://github.com/mattereppe/cloud-native-5g-testbed}.} 
Fig. \ref{fig:usecase} shows the experimental infrastructure and service that will be described by the Context Discovery function. We note that both Kubernetes and OpenStack have their own packet filtering mechanisms, which will be included in the discovery process as ``security functions.''

\subsection{Validation}
\label{sec:validation:validation}

Our validation included functional, implementation, and semantic  tests. Functional validation consisted in retrieving the composition and topology of the whole service chain made by the 5G testbed, Kubernetes cluster, and OpenStack cloud. The discovery starts from the OpenStack \ac{CP} (which can be seen as the `root' of the graph), and then recursively queries additional \acp{CP}, as soon as the references to their Actuators are found in the Results. In our case the discovery stops when no more new services/links are seen, but in more complex scenarios a maximum tree depth for the graph could be set.

\begin{figure*}[t!]
\centering
\includegraphics[width=0.9\textwidth]{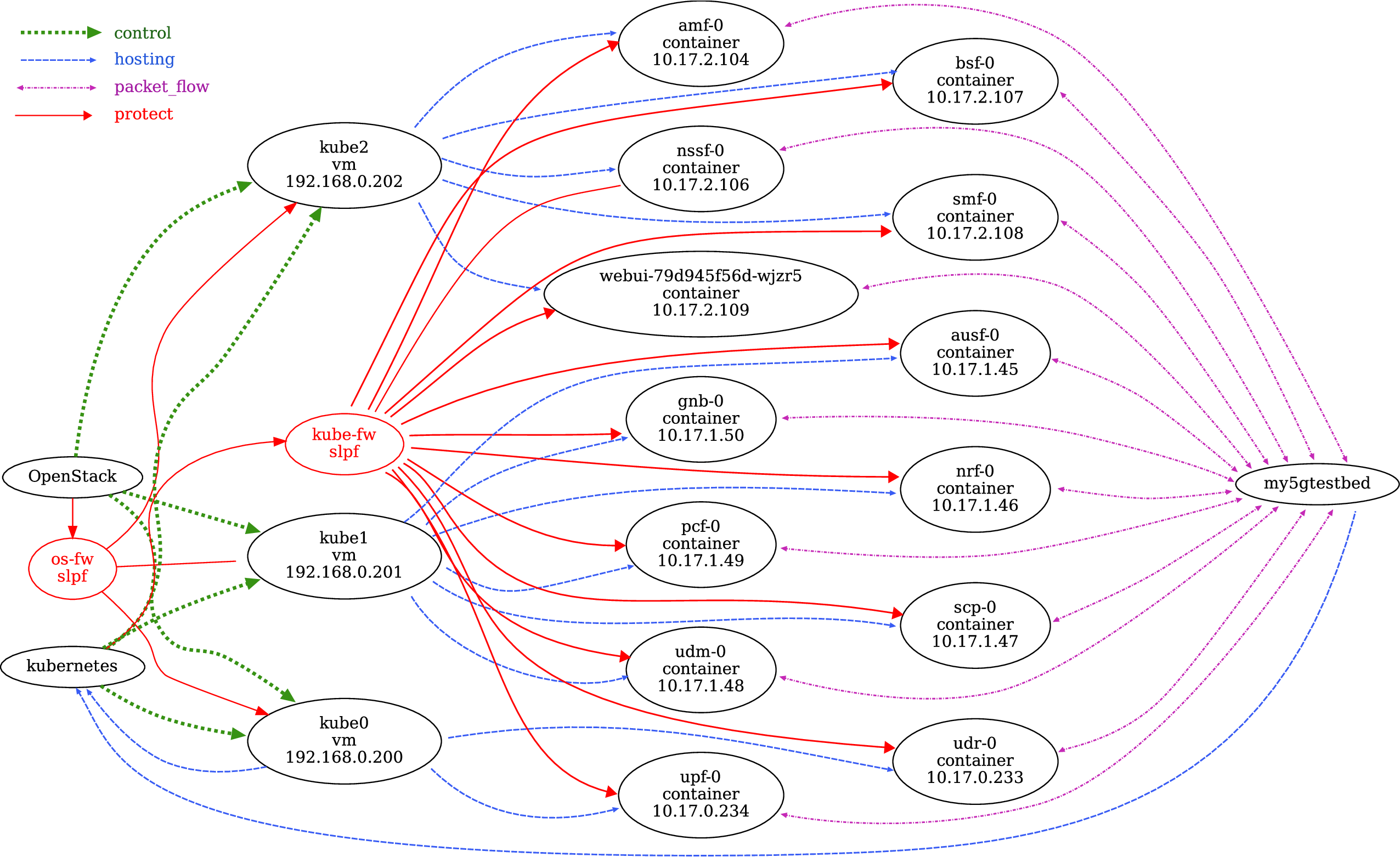}
\caption{Graphical representation of the service composition and topology (only a few properties are shown as example). Red ovals and lines indicate security functions.}
\label{fig:discovery}
\end{figure*}

The reported \code{context} includes many properties, according to the data model outlined in Sec. \ref{sec:ctxd}. For the sake of demonstration, our Producer  creates a visual representation of the service composition and topology, shown in Fig. \ref{fig:discovery}. It includes a few properties only, to avoid cluttering the picture. However, it clearly points out the overall topology and composition of the whole service chain. 
We tested whether the service graph updated correctly after changes. For example, we observed how the \acs{IP} addresses of Kubernetes containers changed when restarting individual pods or the entire service.\footnote{Note that updates must be discovered by the Producer that periodically polls the known \acp{CP}, since there is currently no notification mechanism in \ac{OpenC2}.} 

Implementation tests were conducted to verify the correctness of data types. We used the testing library pytest to provide several combinations of valid, invalid, and null input parameters to all class constructors of the \code{ctxd} data types, for a total number of 34 tests that entirely passed successfully. 

Semantic tests were carried out to demonstrate the correct serialization and deserialization of \ac{OpenC2} messages. We extended existing \ac{OpenC2} \acs{JSON} data schema provided by an external repository\footnote{\url{https://github.com/bberliner/openc2-json-schema}.} with the \code{ctxd} data types, and used this schema to validate the messages in transit between the Producer and the Consumer. Additionally, we artificially injected messages with invalid semantics to verify this is detected and the messages are discarded at both the Producer and the Consumer side. This also holds as preliminary demonstration of the robustness and safety of the code to accidental errors and  fuzzy attacks.

\section{Conclusion}
\label{sec:conclusion}

In this paper, we have described an \ac{OpenC2}-compliant way to discovery the composition and topology of digital services. Our work included the concrete implementation for two of the most significant use cases, namely Kubernetes and OpenStack services. We have also validated our implementation for functional and semantic correctness.

As further extension, we plan to support additional environments, including cloud, \ac{IoT}, and \ac{NFV}/\ac{SDN} installations, both developing further Actuator Managers and integrating \ac{OpenC2} capabilities into native code. Automatic discovery of service chains represents the first steps towards the usage of generative \ac{AI} systems for identification of possible attack paths and elaboration of custom protection strategies.

\section*{Acknowledgments}

This project has received funding from the European Union’s Horizon Europe Research and Innovation Programme under grant agreement No. 101168144 (MIRANDA). 
The views and opinions expressed are those of the authors only and do not necessarily reflect those of the European Union or the European Cybersecurity Competence Centre. 
Neither the European Union nor the granting authority can be held responsible.


\bibliographystyle{IEEEtran} 
\bibliography{IEEEabrv,Journal_abbr,biblioSecurity,biblioContextDiscovery,matteo, tesi}

\end{document}

%% file: acronyms.tex
\usepackage{acronym}

\acrodef{3GPP}{3rd Generation Partnership Project}
\acrodef{5GC}{5G Core Network}
\acrodef{AAG}{Analytical Attack Graph}
\acrodef{ABAC}{Attributed-Based Access Control}
\acrodef{ACTI}{Actionable \acl{CTI}}
\acrodef{ACL}{Access Control List}
\acrodef{ATI}{Actionable Threat Intelligence}
\acrodef{AE}{Analytics Engine}
\acrodef{AI}{Artificial Intelligence}
\acrodef{API}{Application Programming Interface}
\acrodef{APT}{Advanced Persistent Threat}
\acrodef{AR}{Autonomous response}
\acrodef{AWS}{Amazon Web Services}
\acrodef{BEAM}{Bogdan's Erlang Abstract Machine}
\acrodef{BPF}{Berkeley Packet Filter}
\acrodef{BSD}{Berkeley Software Distribution}
\acrodef{C2}{Command and Control}
\acrodef{CASB}{Cloud Access Security Broker}
\acrodef{CBOR}{Concise Binary Object Representation}
\acrodef{CC}{Context Collector}
\acrodef{CDT}{Cyber-security Digital Twin}
\acrodef{CFA}{Control-Flow Attestation}
\acrodef{CI/CD}{Continuous Integration/Continuous Delivery}
\acrodef{CM}{Context Manager}
\acrodef{CMS}{Cloud Management Software}
\acrodef{CN}{Core Network}
\acrodef{CNAPP}{Cloud-Native Application Protection Platform}
\acrodef{CP}{Context Provider}
\acrodef{CPS}{Cyber–Physical System}
\acrodef{CSF}{Cyber-Security Function}
\acrodef{CSIRT}{Computer Security Incident Response Team}
\acrodef{CSPM}{Cloud Security Posture Management}
\acrodef{CSP}{Cloud Service Provider}
\acrodef{CTI}{Cyber-Threat Intelligence}
\acrodef{CWPP}{Cloud Workload Protection Platform}
\acrodef{DAA}{Direct Anonymous Attestation}
\acrodef{DDoS}{Distributed \ac{DoS}}
\acrodef{DHCP}{Dynamic Host Configuration Protocol}
\acrodef{DHP}{Data Handling Pipeline}
\acrodef{DID}{Decentralized IDentifiers}
\acrodef{DLNA}{Digital Living Network Alliance}
\acrodef{DNS}{Domain Name System}
\acrodef{DoS}{Denial of Service}
\acrodef{DPI}{Deep Packet Inspection}
\acrodef{DS}{Data Streaming}
\acrodef{DSC}{Digital Service Chain}
\acrodef{DSP}{Digital Service Provider}
\acrodef{DT}{Digital Twin}
\acrodef{E2E}{End-to-End}
\acrodef{eMBB}{enhanced Mobile BroadBand}
\acrodef{eBPF}{extended Berkeley Packet Filter}
\acrodef{ECA}{Event-Condition-Action}
\acrodef{EM}{Enrichment Module}
\acrodef{EUI}{Extended Unique Identifier}
\acrodef{FaaS}{Function-as-a-Service}
\acrodef{FL}{Federated Learning}
\acrodef{FSC}{Federated Service Chaining}
\acrodef{FTP}{File Transfer Protocol}
\acrodef{GSM}{Global System for Mobile Communications}
\acrodef{GSMA}{GSM Association}
\acrodef{GUARD}{A cybersecurity framework to GUArantee Reliability and trust for Digital service chains}
\acrodef{GUI}{Graphical User Interface}
\acrodef{HTTP}{Hyper-Text Transfer Protocol}
\acrodef{HTTPS}{Hyper-Text Transfer Protocol over SSL}
\acrodef{I2NSF}{Interface to Network Security Functions}
\acrodef{IaaS}{Infrastructure-as-a-Service}
\acrodef{IaC}{Infrastructure-as-Code}
\acrodef{IACD}{Integrated Adaptive Cyber Defense}
\acrodef{IANA}{Internet Assigned Numbers Authority}
\acrodef{ICT}{Information and Communication Technology}
\acrodef{IdM}{Identity Management}
\acrodef{IDS}{Intrusion Detection System}
\acrodef{IDSA}{ International Data Spaces Architecture}
\acrodef{IETF}{Internet Engineering Task Force}
\acrodef{IoC}{Indicator of Compromise}
\acrodefplural{IoC}[IoCs]{Indicators of Compromise}
\acrodef{IOS}{Internetwork Operating System}
\acrodef{IoT}{Internet of Things}
\acrodef{IP}{Internet Protocol}
\acrodef{IPS}{Intrusion Prevention System}
\acrodef{IPv4}{Internet Protocol version 4}
\acrodef{IPv6}{Internet Protocol version 6}
\acrodef{IR}{Incident Response}
\acrodef{ISP}{Internet Service Provider}
\acrodef{IT}{Information Technology}
\acrodef{JADN}{JSON Abstract Data Notation}
\acrodef{JSON}{JavaScript Object Notation}
\acrodef{LLDP}{Link Layer Discovery Protocol}
\acrodef{LoRa}{Long Range}
\acrodef{LoRaWAN}{Long Range Wide Area Network}
\acrodef{M2M}{Machine-to-Machine}
\acrodef{MAC}{Medium Access Control}
\acrodef{MANO}{Management and Orchestration}
\acrodef{MEC}{Multi-access Edge Computing}
\acrodef{MDR}{Managed Detection and Response}
\acrodef{MIoT}{Massive \ac{IoT}}
\acrodef{MIRANDA}{improved automation in Monitoring, detectIon and Response to cyber-attacks by ActioNable cyber-threat intelligence for Digital systems and infrAstructures}
\acrodef{MISP}{Malware Information Sharing Project} 
\acrodef{MitM}{Man-in-the-Middle}
\acrodef{ML}{Machine Learning}
\acrodef{mMTC}{massive Machine Type Communication}
\acrodef{MQTT}{Message Queuing Telemetry Transport}
\acrodef{MTD}{Malicious Traffic Description} 
\acrodef{MSOC}{Managed SOC}
\acrodef{MUD}{Manufacturer Usage Description}
\acrodef{MSS}{Managed Security Services}
\acrodef{NF}{Network Function}
\acrodef{NFV}{Network Function Virtualization}
\acrodef{OASIS}{Organization for the Advancement of Structured Information Standards}
\acrodef{OODA}{Observe, Orient, Decide, Act}
\acrodef{OpenC2}{Open Command and Control}
\acrodef{OpenDXL}{Open Data eXchange Layer}
\acrodef{OS}{Operating System}
\acrodef{OS-INT}{Open Source Intelligence}
\acrodef{PaaS}{Platform-as-a-Service}
\acrodef{PN}{Petri Network}
\acrodef{QoS}{Quality of Service}
\acrodef{RAN}{Radio Access Network}
\acrodef{RBAC}{Role-Based Access Control}
\acrodef{RFC}{Request for Comments}
\acrodefplural{RFC}[RFCs]{Requests for Comments}
\acrodef{RoT}{Root-of-Trust}
\acrodefplural{RoT}[RoTs]{Roots-of-Trust}
\acrodef{SaaS}{Software-as-a-Service}
\acrodef{SAFE}{SIM Applet For Secure End-2-End}
\acrodef{SASE}{Secure Access Service Edge}
\acrodef{SBoM}{Software Bill of Materials}
\acrodef{SC}{Security Controller}
\acrodef{SCG}{Service Context Graph}
\acrodef{SDM}{Smart Data Model}
\acrodef{SF}{Service Function}
\acrodef{SFC}{Service Function Chaining}
\acrodef{SIEM}{Security Information and Event Management}
\acrodef{SIM}{Subscriber Identity Module}
\acrodef{SLP}{Service Location Protocol}
\acrodef{SLPF}{StateLess Packet Filter}
\acrodef{SOA}{Service-Oriented Architecture}
\acrodef{SOAR}{Security Orchestration and Automated Response}
\acrodef{SOC}{Security Operation Center}
\acrodef{SOCaaS}{\ac{SOC}-as-a-Service}
\acrodef{SPDX}{System Package Data Exchange}
\acrodef{SPF}{Stateless Packet Filtering}
\acrodef{SQL}{Structured Query Language}
\acrodef{SDN}{Software-Defined Networking}
\acrodef{SSDP}{Simple Service Discovery Protocol}
\acrodef{STIX}{Structured Threat Information eXpression}
\acrodef{STIX2}{Structured Threat Information eXpression v2}
\acrodef{TAXII}{Trusted Automated Exchange of Intelligence Information}
\acrodef{TCP}{Transmission Control Protocol}
\acrodef{TEE}{Trusted Execution Environment}
\acrodef{TI}{Threat Intelligence}
\acrodef{TIM}{Threat Intelligence Management}
\acrodef{TL}{Transfer Learning}
\acrodef{TLS}{Transport Layer Security}
\acrodef{TPM}{Trusted Platform Module}
\acrodef{TS}{Time Series}
\acrodefplural{TTP}[TTPs]{Tactics, Techniques, and Procedures}
\acrodef{TTP}{Tactic, Technique, and Procedure}
\acrodef{TS}{Time Series}
\acrodef{UDP}{User Datagram Protocol}
\acrodef{UE}{User Equipment}
\acrodef{UPnP}{Universal Plug and Play}
\acrodef{URI}{Uniform Resource Identifier}
\acrodef{URL}{Uniform Resource Locator}
\acrodef{VC}{Verifiable Credential}
\acrodef{VM}{Virtual Machine}
\acrodef{VNF}{Virtual Network Function}
\acrodef{VoIP}{Voice-over-IP}
\acrodef{UML}{Unified Modeling Language}
\acrodef{XaaS}{Everything-as-a-Service}
\acrodef{XAI}{eXplainable \acl{AI}}
\acrodef{XDR}{eXtended Detection and Response}
\acrodef{XML}{eXtensible Markup Language}
\acrodef{XSS}{Cross-Site Scripting}
\acrodef{YAML}{YAML Ain't Markup Language}
\acrodef{WAF}{Web Application Firewall}
\acrodef{WS-DD}{Web Services Dynamic Discovery}
\acrodef{ZT}{Zero Trust}